\documentclass[journal=jctcce,manuscript=article]{achemso}
\usepackage{amssymb,booktabs,adjustbox}
\usepackage{graphicx}
\usepackage{bm}
\usepackage{mathtools}
\usepackage{xcolor}
\usepackage{hyperref}

\newcommand{\addrOne}{Key Laboratory of Theoretical and Computational Photochemistry, Ministry of Education, College of Chemistry, Beijing Normal University, Beijing 100875, People's Republic of China}
\newcommand{\addrTwo}{Institute for Advanced Study, Beijing Normal University, Beijing 100875, People's Republic of China}

\title{A Quantum Algorithm for Non-Markovian Open-System Dynamics via Pseudomode Embedding}
\author{Wencheng Zhao}
\affiliation{\addrOne}

\author{Jiajun Ren}
\affiliation{\addrOne}
\alsoaffiliation{\addrTwo}
\email{jjren@bnu.edu.cn}

\author{Wei-Hai Fang}
\affiliation{\addrOne}
\alsoaffiliation{\addrTwo}

\begin{document}

\begin{abstract}
Accurate simulation of non-Markovian open quantum dynamics has long been computationally demanding  for classical computers.
Although quantum computing offers the potential to accelerate such simulations, efficiently representing environmental memory on quantum circuits remains a key challenge.
In this work, we develop a quantum algorithm that combines pseudomode embedding with Stinespring dilation.
We represent the environment by a set of coupled, damped oscillators whose parameters are optimized to reproduce the bath correlation functions. The resulting Lindblad dynamics of the enlarged system is then propagated without postselection.
Benchmarks on the spin--boson model and nonadiabatic dynamics near a conical intersection in pyrazine show good agreement with analytical and time-dependent matrix product state results, respectively.
We systematically assess the errors arising from environmental
representation, quantum propagation, and finite sampling.
For fixed system operators and a fixed number of environmental channels, both the qubit count and the number of Pauli strings in the dilation generator grow at most polynomially with the number of pseudomodes and the local Fock dimension.
Importantly, the absence of postselection ensures that the number of samples sufficient to estimate a observable at a given
time to a prescribed statistical precision is independent of the
number of propagation steps.
Our work provides a systematic framework for simulating
non-Markovian dynamics on quantum computers.
\end{abstract}

\section{Introduction}

Real quantum systems inevitably interact with their surrounding environments and therefore require the framework of open quantum systems to describe their dynamics. System--environment coupling causes dissipation, decoherence, and relaxation, and can also substantially affect quantum coherence, energy transfer, and particle transport \cite{10.1093/acprof:oso/9780199213900.001.0001,doi:10.1142/8334,RevModPhys.88.021002,RevModPhys.89.015001,10.1063/5.0011599}. Open-system dynamics is thus an important theoretical basis for dissipative processes in condensed-matter \cite{doi:10.1142/8334,PhysRevLett.111.086601}, relaxation and charge and energy transfer in condensed-phase molecular systems \cite{10.1093/oso/9780198529798.001.0001,10.1063/5.0011599}, and coherence preservation and quantum memory in quantum information processing \cite{RevModPhys.88.045005}.

Accurate dynamical simulation remains computationally difficult for open systems with structured environments and significant non-Markovian effects. To retain the influence of environmental memory on the system, additional environmental degrees of freedom or auxiliary information must be retained explicitly or implicitly. As the system size and environmental complexity increase, these degrees of freedom rapidly increase computational and storage requirements \cite{Rivas2014QuantumNC,RevModPhys.89.015001}. Controlling this complexity while retaining non-Markovian environmental effects is therefore a central problem in open-system simulations.

Several accurate classical methods have been developed. Hierarchical equations of motion (HEOM) describe environmental memory with auxiliary density operators \cite{PhysRevA.41.6676,10.1063/5.0011599}. Multiconfiguration time-dependent Hartree (MCTDH) methods and their multilayer extensions compress high-dimensional system--environment wave functions through multiconfiguration expansions \cite{wang2003multilayer}. Reaction-coordinate mappings and effective-mode methods introduce a finite number of auxiliary environmental degrees of freedom and include part of the memory explicitly in an enlarged system \cite{10.1063/1.449017,10.1063/1.3532408,PhysRevA.90.032114,Strasberg_2016,Nazir2018,PhysRevA.55.2290,PhysRevA.64.053813,PhysRevA.80.012104,PhysRevLett.120.030402,PhysRevResearch.2.043058,PhysRevA.101.052108,PhysRevLett.136.090403}. Although these methods accurately describe non-Markovian dynamics under different conditions, their cost grows rapidly with the auxiliary hierarchy, the number of configurations, or the explicit environmental degrees of freedom, limiting simulations of large systems.

Quantum computing offers a possible way to ease the computational bottleneck associated with a high-dimensional state space. Direct classical representation of a general pure state in a Hilbert space of dimension $D_{\mathrm H}$ requires $O(D_{\mathrm H})$ complex amplitudes, whereas $n_q=\lceil\log_2D_{\mathrm H}\rceil$ qubits provide the corresponding quantum state space and allow its evolution to be implemented by a quantum circuit. Quantum computing therefore offers a potential advantage for the classical storage and propagation bottlenecks of many-body quantum dynamics \cite{feynman1982simulating,lloyd1996universal,RevModPhys.86.153,PhysRevLett.118.010501,PhysRevLett.123.050503,daley_practical_2022}. Reduced open-system dynamics is usually nonunitary, however, and must be converted into a form suitable for quantum circuits.

Several quantum algorithms have been developed to simulate
finite-dimensional Lindblad dynamics. These include methods based
on quantum channels and unitary dilation
\cite{PhysRevA.91.062308,hu_quantum_2020},
ancilla collision models \cite{PhysRevLett.126.130403},
as well as quantum trajectories, randomized schemes, and variational
approaches
\cite{Watad_2024,10.1021/acs.jpclett.4c00576,Chen2025randomizedmethod}.
Ding et al. developed a systematic framework for constructing
Lindblad quantum simulation algorithms of arbitrarily high order
\cite{PRXQuantum.5.020332}. Their method converts numerical expansions
of a stochastic Schr\"odinger equation into Kraus representations
and Hamiltonian-generated Stinespring dilations. It jointly treats
Hamiltonian and dissipative contributions and provides rigorous
bounds on discretization errors and ancilla requirements.
Each step uses joint unitary evolution followed by discarding and
re-preparing the ancilla, yielding a completely positive,
trace-preserving channel without postselection. This avoids the
cumulative loss of success probability that can arise in stepwise
postselected schemes.

Applying these algorithms directly to the original system does not, in general, capture non-Markovian reduced dynamics. Environmental memory must first be incorporated into the dynamical representation. Recent proposals use path integrals and influence functionals, stochastic quantum trajectories and quantum-state diffusion, generalized quantum master equations, or auxiliary-environment representations \cite{PhysRevResearch.6.013135,10.1063/5.0258227,10.1021/acs.jctc.5c00517,PhysRevA.110.032620,10.1021/acs.jctc.4c01565,Guimaraes2024digitalquantum,10.1063/5.0268071}. They encode memory in historical paths, random pure states, auxiliary hierarchies, or enlarged environmental degrees of freedom, but also require resources for auxiliary spaces, trajectory sampling, measurements, or classical preprocessing. A key issue in non-Markovian quantum simulation is thus to retain environmental memory in a compact dynamical representation suitable for circuit propagation.

An effective-environment representation provides a natural route
\cite{PhysRevA.101.052108}. Auxiliary modes coupled to the system
are used to reproduce the environmental correlation functions
that determine its reduced dynamics. Early related work represented
structured environments using discrete auxiliary modes
\cite{PhysRevA.55.2290,PhysRevA.64.053813,PhysRevA.80.012104}.
For initially factorized, linearly coupled Gaussian environments,
Tamascelli et al. established that matching
environmental first moments and two-time correlation functions
guarantees identical reduced system dynamics
\cite{PhysRevLett.120.030402,PhysRevResearch.2.043058}.
In the damped-mode representation used here, the auxiliary modes
are subject to local losses described by Markovian baths, so the
enlarged system follows a time-local Lindblad equation:
\begin{equation}
S+E_{\mathrm{non\text{-}Markovian}}
\xrightarrow{\mathrm{effective\ modes}}
(S+R)+E'_{\mathrm{Markovian}}.
\end{equation}
Here $R$ denotes the auxiliary modes and $E'$ the residual baths
responsible for their damping. Environmental memory is retained
in the explicit dynamics of $S+R$, while the reduced dynamics of $S$
can remain non-Markovian after tracing out $R$.

At fixed local cutoff dimension, the auxiliary-environment
Hilbert-space dimension still grows exponentially with the number
of modes. Quantum encoding provides a compact representation of
the enlarged state, whose time-local dynamics can be propagated
using Lindblad quantum algorithms.

In this work, we combine the damped auxiliary-mode representation
of Ref.~\cite{PhysRevA.101.052108} with the first-order Lindblad
quantum simulation scheme proposed by Ding et al.
\cite{PRXQuantum.5.020332}.. We develop the effective-environment
parameter construction and quantum-circuit implementation,
and assess environmental reconstruction and propagation accuracy
separately. The spin-boson model provides an analytical benchmark
for reduced dynamics and convergence tests for time discretization,
Trotter decomposition, and sampling. The pyrazine example extends
the framework to coupled electronic and vibrational dynamics with
independent environmental channels. We further derive structural
resource estimates for the required qubits and the Pauli terms
of the one-step dilation generator.

\section{Theoretical framework: pseudomode embedding and quantum-circuit propagation}
\label{sec:framework}

\begin{figure}[h]
    \centering
    \includegraphics[width=\linewidth]{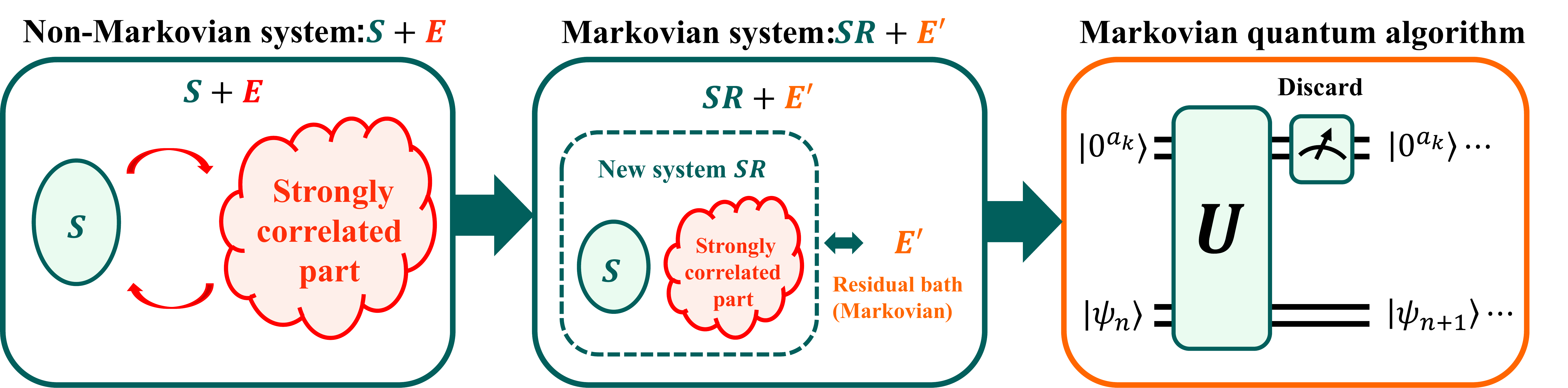}
    \caption{Schematic of the effective-environment embedding and
    quantum simulation. Effective modes $R$ capture environmental
    memory, and the resulting Lindblad dynamics of $S+R$ is simulated
    by repeated unitary dilation steps.}
    \label{fig:processfig}
\end{figure}

The central idea is to represent environmental memory through a finite
auxiliary environment $R$. As illustrated in Fig.~\ref{fig:processfig},
the system $S$ and effective modes $R$ form an enlarged system governed
by a time-local Lindblad equation, while the residual environment $E'$
provides Markovian dissipation. We simulate the enlarged dynamics
through repeated unitary dilation steps, preparing and discarding
an algorithmic ancilla at each step without postselection.

\subsection{Environmental equivalence and mapping target}
\label{subsec:environment-equivalence}

Consider a system $S$ coupled to an original environment $E$ through
\begin{equation}
\hat H_{SE}=\hat H_S+\hat H_E+
\sum_{j=1}^{\kappa}\hat A_{S,j}\otimes\hat G_{E,j},
\label{eq:original-hamiltonian}
\end{equation}
where $\kappa$ is the number of coupling channels,
$\hat A_{S,j}$ acts on the system, and $\hat G_{E,j}$ acts on the
environment. The reduced system dynamics is obtained by tracing
out the environment:
\begin{equation}
\rho_S^E(t)=\operatorname{Tr}_E\!\left[
e^{-i\hat H_{SE}t}\rho_{SE}(0)e^{i\hat H_{SE}t}\right].
\label{eq:original-reduced-dynamics}
\end{equation}
For the environmental-equivalence construction below, we assume
an initially factorized state,
$\rho_{SE}(0)=\rho_S(0)\otimes\rho_E(0)$.

We introduce an auxiliary environment $R$, while keeping the system
Hamiltonian $\hat H_S$, system-side coupling operators
$\hat A_{S,j}$, and system initial state $\rho_S(0)$ unchanged.
Its coupling operators are denoted by $\hat F_{R,j}$.
Following Ref.~\cite{PhysRevA.101.052108}, we consider harmonic
bosonic environments initially in Gaussian states, with coupling
operators linear in the environmental creation and annihilation
operators. The auxiliary Lindblad operators are also linear,
and the initial state is factorized,
$\rho_{SR}(0)=\rho_S(0)\otimes\rho_R(0)$.

The environmental correlation functions are defined by the
environmental dynamics alone, without including the
system--environment interaction in their evaluation.
For the original environment $E$, the two-time correlation
function is
\begin{equation}
C^E_{jj'}(t,s)=
\operatorname{Tr}_E\!\left[
\hat G_{E,j}(t)\hat G_{E,j'}(s)\rho_E(0)
\right],
\label{eq:two-time-correlation-general}
\end{equation}
where the environmental coupling operators evolve according to
$\hat G_{E,j}(t)=e^{i\hat H_Et}\hat G_{E,j}e^{-i\hat H_Et}$.
For the dissipative auxiliary environment $R$, the corresponding
correlation function is
\begin{equation}
C^R_{jj'}(t,s)=\operatorname{Tr}_R\!\left[
\hat F_{R,j}e^{\mathcal L_R(t-s)}
\left(\hat F_{R,j'}e^{\mathcal L_Rs}[\rho_R(0)]\right)
\right],
\qquad t\geq s\geq0,
\label{eq:auxiliary-two-time-correlation}
\end{equation}
where $\mathcal L_R$ describes the auxiliary modes'
Hamiltonian evolution and local damping
\cite{PhysRevA.101.052108}.

Under these conditions, Tamascelli et al. established that matching
environmental first moments and two-time correlation functions
guarantees identical reduced system dynamics
\cite{PhysRevLett.120.030402}.
For the thermal target baths and auxiliary vacuum used here,
the linear coupling operators have zero mean,
$\langle\hat G_{E,j}(t)\rangle_E
=\langle\hat F_{R,j}(t)\rangle_R=0$.
The equivalence condition therefore reduces to
\begin{equation}
\boxed{
C^{R}_{jj'}(t,s)=C^{E}_{jj'}(t,s)
\quad\forall j,j',\;0\leq s\leq t
\quad\Longrightarrow\quad
\rho_S^R(t)=\rho_S^E(t).}
\label{eq:environment-equivalence}
\end{equation}
Here $\rho_S^R(t)=\operatorname{Tr}_R[\rho_{SR}(t)]$.
For Gaussian environments, first moments and two-time correlation
functions determine the higher-order correlations relevant to
the reduced dynamics. The equivalence thus requires matching
these quantities, rather than identical environmental structures.
In numerical implementations, we assess the accuracy of this
correlation matching. Non-Gaussian environments generally require
additional higher-order correlation information.

\subsection{Implementation with damped auxiliary oscillators}
\label{subsec:damped-oscillator-embedding}

For a stationary environment,
$C^E_{jj'}(t,s)=C^E_{jj'}(t-s)$.
We represent this correlation structure using an auxiliary
environment $R$ of $N$ interacting damped oscillators
\cite{PhysRevA.101.052108}. In a chain parametrization,
\begin{align}
\hat H_R&=\sum_{n=1}^{N}\Omega_n\hat b_n^\dagger\hat b_n
+\sum_{n=1}^{N-1}g_n
\left(\hat b_n\hat b_{n+1}^\dagger+
\hat b_n^\dagger\hat b_{n+1}\right),
\label{eq:auxiliary-hamiltonian}\\
\hat F_{R,j}&=\sum_{n=1}^{N}
\left(c_{nj}\hat b_n+c_{nj}^*\hat b_n^\dagger\right).
\label{eq:auxiliary-coupling}
\end{align}
The parameters $\Omega_n$, $g_n$, and $c_{nj}$ determine oscillator
frequencies, neighboring-mode couplings, and system--mode couplings,
respectively. We take $\Omega_n\in\mathbb R$, $g_n>0$,
and $\Gamma_n>0$.
Here $N$ counts the modes in the auxiliary
environment. For independent bath channels, separate chains with
$N_j$ modes are constructed, giving a total mode number
$N_{\mathrm{pm}}=\sum_{j=1}^{\kappa}N_j$.
When discussing a single chain, $N$ denotes its mode number.
The equations below refer to the displayed $N$-mode environment.
For independent chains, their Hamiltonians and dissipators are
summed over all chains, giving $N_{\mathrm{pm}}$ jump operators.

The enlarged Hamiltonian is
\begin{equation}
\hat H_{SR}=\hat H_S\otimes\hat I_R
+\hat I_S\otimes\hat H_R
+\sum_{j=1}^{\kappa}\hat A_{S,j}\otimes\hat F_{R,j}.
\label{eq:embedded-hamiltonian}
\end{equation}
Each auxiliary oscillator is subject to local loss described
by a Markovian bath. The joint state satisfies
\begin{equation}
\frac{d\rho_{SR}}{dt}
=\mathcal L_{SR}[\rho_{SR}]
=-i[\hat H_{SR},\rho_{SR}]
+\sum_{n=1}^{N}\mathcal D[\hat V_n]\rho_{SR},
\label{eq:embedded-lindblad}
\end{equation}
where
$\hat V_n=\hat I_S\otimes\sqrt{\Gamma_n}\hat b_n$
and
\begin{equation}
\mathcal D[\hat V_n]\rho_{SR}
=\hat V_n\rho_{SR}\hat V_n^\dagger
-\frac12\{\hat V_n^\dagger\hat V_n,\rho_{SR}\}.
\end{equation}
Here $\hat b_n$ acts on auxiliary mode $n$.

Let $|0\rangle_R=\bigotimes_{n=1}^{N}|0\rangle_n$ denote the
joint vacuum of all auxiliary modes.
Because $\hat H_R$ conserves the total auxiliary-mode excitation
number and $\hat b_n|0\rangle_R=0$ for every $n$, the state
$\rho_R^{\rm ss}=|0\rangle_R\langle0|$ is stationary under the
free auxiliary-environment dynamics. We use it as the initial
effective-environment state.
This auxiliary vacuum does not require the target bath to be
at zero temperature. For a finite-temperature target bath,
the effective parameters are fitted to its temperature-dependent
correlation functions, and the resulting representation is tested
against the dynamical benchmarks below.

With this stationary initial state,
Eq.~\eqref{eq:auxiliary-two-time-correlation} becomes
\begin{equation}
C^R_{jj'}(t)=\operatorname{Tr}_R\!\left[
\hat F_{R,j}e^{\mathcal L_Rt}
\left(\hat F_{R,j'}\rho_R^{\rm ss}\right)
\right],\qquad t\geq0.
\label{eq:auxiliary-correlation}
\end{equation}
Here $\mathcal L_R$ is obtained from
Eq.~\eqref{eq:embedded-lindblad} by removing the system and its
coupling to the auxiliary modes.
On a prescribed interval $[0,T]$, we adjust
\begin{equation}
\boldsymbol\theta_R=
\left\{
\Omega_n,\Gamma_n\;(n=1,\ldots,N);
\quad c_{nj}\;(n=1,\ldots,N;\ j=1,\ldots,\kappa);
\quad g_n\;(n=1,\ldots,N-1)
\right\}
\label{eq:embedding-parameters}
\end{equation}
so that $C^R_{jj'}(t;\boldsymbol\theta_R)$ reproduces
$C^E_{jj'}(t)$ to the required numerical accuracy.

\subsection{Quantum-circuit implementation of the enlarged Lindblad dynamics}
\label{subsec:lindblad-quantum-simulation}

Once the effective environment has been constructed, we encode
the enlarged system $S+R$ in quantum registers using finite Fock
bases for the auxiliary modes and any bosonic system degrees of
freedom. We then implement its Lindblad evolution through the
quantum propagation scheme described below.

The enlarged-system Lindblad generator is
\begin{equation}
\mathcal L_{SR}[\rho]=-i[\hat H_{SR},\rho]
+\sum_{\ell=1}^{L}\mathcal D[\hat V_\ell]\rho,
\label{eq:general-lindblad}
\end{equation}
where $L$ is the number of jump operators, equal to the total
auxiliary-mode number in the model used here.
We adopt the first-order scheme developed by Ding et al.
\cite{PRXQuantum.5.020332}. For a time step
$\Delta t=T_{\mathrm{evo}}/N_L$, the Euler--Maruyama construction
gives the approximate Kraus operators
\begin{align}
\hat K_0&=\hat I+
\left(-i\hat H_{SR}
-\frac12\sum_{\ell=1}^{L}\hat V_\ell^\dagger\hat V_\ell\right)
\Delta t,
\label{eq:kraus-no-jump}\\
\hat K_\ell&=\sqrt{\Delta t}\,\hat V_\ell,
\qquad \ell=1,\ldots,L.
\label{eq:kraus-jump}
\end{align}

The map defined by these Kraus operators approximates the
Lindblad channel with one-step state error $O(\Delta t^2)$
in trace norm, and
$\sum_{\ell=0}^{L}\hat K_\ell^\dagger\hat K_\ell
=\hat I+O(\Delta t^2)$.
To implement a trace-preserving quantum channel, we introduce
an ancilla register with basis states
$\{|0\rangle_A,\ldots,|L\rangle_A\}$ and construct the
dilated Hamiltonian
\begin{equation}
\widetilde{\hat H}=
\sqrt{\Delta t}\,|0\rangle_A\langle0|\otimes\hat H_{SR}
+\sum_{\ell=1}^{L}
\left(
|\ell\rangle_A\langle0|\otimes\hat V_\ell
+|0\rangle_A\langle\ell|\otimes\hat V_\ell^\dagger
\right).
\label{eq:dilation-generator}
\end{equation}
The corresponding one-step unitary is
\begin{equation}
\widetilde{\hat U}_{\Delta t}
=\exp\!\left(-i\sqrt{\Delta t}\,\widetilde{\hat H}\right).
\label{eq:dilated-unitary}
\end{equation}

At each step, prepare $A$ in $|0\rangle_A$, apply
$\widetilde{\hat U}_{\Delta t}$, and discard the ancilla:
\begin{equation}
\rho_{SR}^{(k+1)}
=\operatorname{Tr}_A\!\left[
\widetilde{\hat U}_{\Delta t}
\left(|0\rangle_A\langle0|\otimes\rho_{SR}^{(k)}\right)
\widetilde{\hat U}_{\Delta t}^\dagger
\right].
\label{eq:quantum-channel-step}
\end{equation}
Only the ancilla $A$ is reset between steps.
The state of $S+R$ is retained and continues to evolve,
preserving the environmental memory encoded in $R$.

Following the weak-error convention of
Ref.~\cite{PRXQuantum.5.020332}, we measure density-operator
errors in trace norm,
$\|\hat X\|_1=\operatorname{Tr}\sqrt{\hat X^\dagger \hat X}$.
Denoting the implemented channel by $\Phi_{\Delta t}$,
for a fixed finite-dimensional model and sufficiently small
$\Delta t$ we have
\begin{equation}
\left\|\Phi_{\Delta t}(\rho)
-e^{\mathcal L_{SR}\Delta t}(\rho)\right\|_1
=O(\Delta t^2).
\label{eq:channel-local-error}
\end{equation}
With exact implementation of each dilated unitary,
$N_L=T_{\mathrm{evo}}/\Delta t$ steps give
\begin{equation}
\left\|\rho_{SR}^{(N_L)}
-e^{\mathcal L_{SR}T_{\mathrm{evo}}}
  [\rho_{SR}(0)]\right\|_1
=O(T_{\mathrm{evo}}\Delta t).
\label{eq:channel-global-error}
\end{equation}
The constants depend on the fixed Hamiltonian and jump
operators but not on $\Delta t$.
The implemented channel is completely positive and trace preserving
and sums all ancilla outcomes without postselection.
We implement Eq.~\eqref{eq:dilated-unitary} using a
Trotter--Suzuki decomposition and assess its error separately
from the first-order time-discretization error.

\subsection{Two levels of accuracy assessment}
\label{subsec:error-definitions}

We distinguish two levels of accuracy.
The first concerns environmental-correlation reconstruction
and the effect of Fock truncation on reduced dynamics.
Correlation reconstruction is performed for the untruncated
auxiliary environment and depends on the mode number and
fitted parameters, while the cutoff dimension $D$ enters
the finite-dimensional dynamical simulation.
We assess this level using target correlation functions,
analytical dynamics, and results at different cutoffs.

The second concerns quantum-algorithm propagation errors after
fixing the effective environment and cutoff.
These include first-order time-discretization error,
Trotter--Suzuki decomposition error, and statistical error
from finite sampling.
Propagation errors are assessed using references with the same
effective environment and Fock cutoffs. The reference is chosen
to isolate the error contribution under examination.
The specific comparisons are presented with the numerical results.

\section{Numerical simulations}
\label{sec:numerics}

\subsection{Spin-boson model and units}
\label{subsec:spin-boson-model}

We consider the spin-boson model of Ref.~\cite{PhysRevA.101.052108},
\begin{equation}
\hat H=\frac{\omega_0}{2}\hat \sigma_z+
\int_0^\infty d\omega\,\omega \hat a_\omega^\dagger \hat a_\omega+
\frac{k}{2}\hat \sigma_z\int_0^\infty d\omega\,g(\omega)
(\hat a_\omega+\hat a_\omega^\dagger).
\label{eq:benchmark-hamiltonian}
\end{equation}
Here $g(\omega)$ is real, the spectral density is
$J(\omega)=\pi|g(\omega)|^2$, and the system coupling
operator is $\hat A_{S,1}=(k/2)\hat \sigma_z$.
The bath has an exponentially cut off Ohmic spectral density,
$J(\omega)=\pi\omega e^{-\omega/\Omega_c}$, where $\Omega_c$
is the cutoff frequency. We set $\hbar=1$ and use $\Omega_c$
as the frequency unit, expressing time and frequency as
$\Omega_ct$ and $\omega/\Omega_c$, respectively.
The system parameters are $\omega_0=4\Omega_c$ and $k=1$,
and the initial state is
$|+\rangle=(|0\rangle+|1\rangle)/\sqrt2$.
The correlation-function reconstruction in
Fig.~\ref{fig:correlation-reconstruction} and the analytical
dynamical benchmark are performed at
$k_{\mathrm B}\mathcal T=\Omega_c$, corresponding to
$\beta\Omega_c=1$.

This is a pure-dephasing spin-boson model.
Since $[\hat H_S,\hat H_{SB}]=0$, the populations in the
$\hat \sigma_z$ basis remain constant, while the coherence evolves as
\begin{equation}
\rho_{01}^{\mathrm{ana}}(t)
=e^{-i\omega_0t+k^2\Gamma(t)}\rho_{01}(0),
\qquad
\Gamma(t)=
\int_0^\infty\frac{d\omega}{\pi}J(\omega)
\coth\!\left(\frac{\beta\omega}{2}\right)
\frac{\cos(\omega t)-1}{\omega^2}.
\label{eq:benchmark-exact-solution}
\end{equation}
We use this analytical solution as the reference for the
cutoff comparison and dynamical benchmark below.

The target bath correlation function is
\begin{equation}
C_{\mathrm{exact}}(t)=\frac{1}{\pi}\int_0^\infty
J(\omega)\left[
\coth\left(\frac{\beta\omega}{2}\right)\cos(\omega t)
-i\sin(\omega t)
\right]d\omega.
\end{equation}
We fit the target correlation function with a finite sum of
exponentials,
\begin{equation}
C_{\mathrm{exact}}(t)\approx
\sum_{k=1}^{N}w_k^{\mathrm{tar}}
e^{\lambda_k^{\mathrm{tar}}t},
\qquad t\in[0,T],
\label{eq:target-exponential-fit}
\end{equation}
where $w_k^{\mathrm{tar}}$ and $\lambda_k^{\mathrm{tar}}$
are complex weights and poles.
We then use these fitted quantities to determine the
effective-mode parameters. The fitting and parameter-inversion
procedure is described in Appendix~\ref{app:inverse_workflow}.

To compare the target and reconstructed correlation functions
in the frequency domain, we define the Fourier transform as
\begin{equation}
C_{\mathrm{exact}}(\omega)=
\int_{-\infty}^{\infty}e^{i\omega t}
C_{\mathrm{exact}}(t)\,dt,
\end{equation}
where $C_{\mathrm{exact}}(-t)=C_{\mathrm{exact}}(t)^*$
for the stationary bath.

\subsection{Effective-environment reconstruction and the effect of the cutoff dimension}
\label{subsec:environment-convergence}

\begin{figure}[t]
\centering
\includegraphics[width=\linewidth]{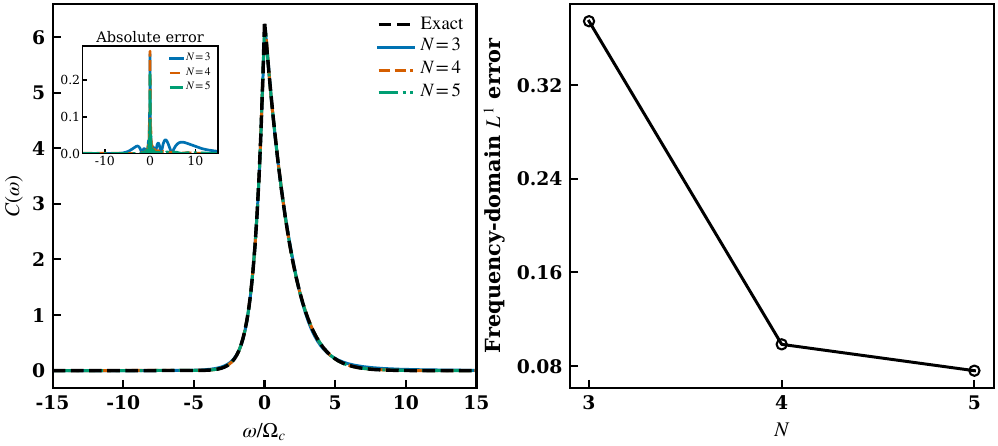}
\caption{Reconstruction of the target environmental frequency-domain
correlation function and its error for $N=3,4,5$ effective modes
in the spin-boson model at $\beta\Omega_c=1$.
In the left main panel, the black dashed line is
$C_{\mathrm{exact}}(\omega)$ and the colored curves are
$C_{\mathrm{inv}}^{(N)}(\omega)$.
The inset gives the pointwise absolute error in
Eq.~\eqref{eq:correlation-error}; the right panel gives the
integrated absolute error $E_{L^1}^{(\omega)}(N)$ in
Eq.~\eqref{eq:frequency-l1-error}.
The $N=3$ parameters are also used for the dynamical benchmark
in Fig.~\ref{fig:benchmark-dynamics}.}
\label{fig:correlation-reconstruction}
\end{figure}

We first examine how the number $N$ of auxiliary modes affects
reconstruction of the environmental correlation function.
The left main panel of Fig.~\ref{fig:correlation-reconstruction}
compares the target frequency-domain correlation function with
effective-environment results for different $N$.
The inset shows the pointwise absolute error
\begin{equation}
\delta_C^{(N)}(\omega)=
\left|C_{\mathrm{inv}}^{(N)}(\omega)
-C_{\mathrm{exact}}(\omega)\right|,
\label{eq:correlation-error}
\end{equation}
where $C_{\mathrm{inv}}^{(N)}(\omega)$ is the correlation
function reconstructed from $N$ effective modes.
To measure the accumulated difference over the frequency
interval, we define
\begin{equation}
E_{L^1}^{(\omega)}(N)=
\int_{\omega_{\min}}^{\omega_{\max}}
\left|C_{\mathrm{inv}}^{(N)}(\omega)
-C_{\mathrm{exact}}(\omega)\right|\,d\omega.
\label{eq:frequency-l1-error}
\end{equation}
With $\Omega_c=1$ as the frequency unit, the interval is
$\omega/\Omega_c\in[-15,15]$.
The integral is evaluated using the trapezoidal rule on the
frequency grid.

Over the tested range $N=3,4,5$, the integrated absolute error
decreases overall as the mode number increases.
This shows that the parameter-inversion procedure produces
damped-mode environments whose correlation functions approach
the target more closely as additional modes are included.
The result supports the effective-environment construction
used in our framework and identifies the mode number as a
practical parameter for balancing reconstruction accuracy
against quantum resource requirements.

We next examine the effect of the local Fock cutoff dimension
$D$ on the coherence dynamics. We directly solve the
enlarged-system Lindblad equation numerically, keeping the
three-mode parameters in
Table~\ref{tab:spin-boson-effective-modes} fixed and varying
$D=2,4,8$. The system starts in $|+\rangle$, and all auxiliary
modes start in vacuum. We record the coherence at 101 uniformly
spaced times over $0\leq\Omega_ct\leq10$ and compare it with
the analytical solution in Eq.~\eqref{eq:benchmark-exact-solution}.
The absolute deviation is defined as
\begin{equation}
\epsilon_D(t)=
\left|\rho_{01}^{(D)}(t)-\rho_{01}^{\mathrm{ana}}(t)\right|.
\label{eq:fock-truncation-error}
\end{equation}

The reference is the analytical solution of the original
continuous-bath model, so $\epsilon_D(t)$ includes errors from
effective-environment reconstruction and Fock truncation,
as well as numerical integration and interpolation.
This calculation uses direct master-equation evolution;
Stinespring time discretization, Trotter decomposition,
and finite sampling are not involved.

\begin{figure}[!t]
\centering
\includegraphics[width=\linewidth]{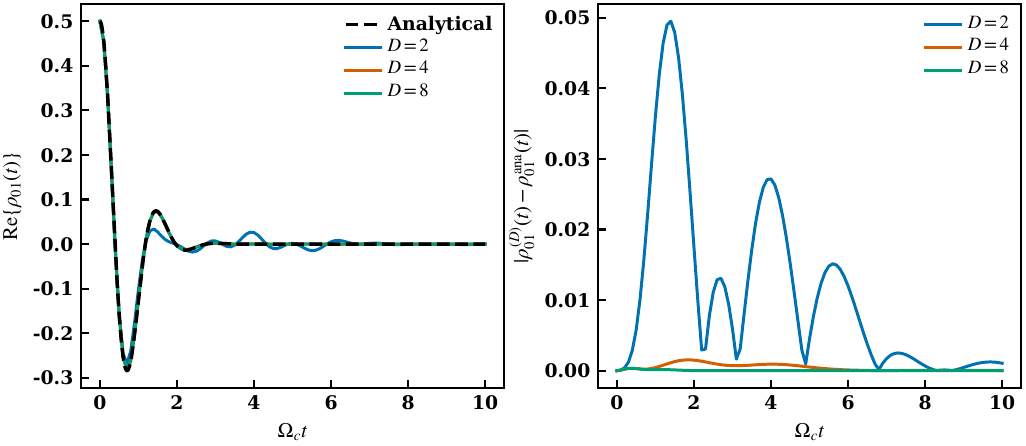}
\caption{Effect of the local bosonic Fock cutoff dimension $D$
on spin-boson coherence dynamics.
The left panel compares the analytical result with
$\operatorname{Re}\rho_{01}(t)$ for different $D$.
The right panel shows the complex-coherence deviation defined
in Eq.~\eqref{eq:fock-truncation-error}.
The real and imaginary parts of the analytical solution are
interpolated separately to the numerical time points.}
\label{fig:fock-truncation-convergence}
\end{figure}

In Fig.~\ref{fig:fock-truncation-convergence}, the $D=2$
coherence curve differs visibly from the analytical solution,
whereas the $D=4$ and $D=8$ curves are close at the plotted
resolution and show smaller deviations.
For the parameters and time interval considered, this indicates
that the coherence dynamics can be reproduced using a modest
local Fock cutoff, supporting a compact quantum-register
implementation of the effective modes.
The comparison provides a practical basis for selecting the
local cutoff for the subsequent quantum-circuit calculations.

\subsection{Quantum simulation benchmark against the analytical solution}
\label{subsec:spin-boson-benchmark}

At $\beta\Omega_c=1$, we compare the quantum-simulation results
with the analytical solution in
Eq.~\eqref{eq:benchmark-exact-solution}.
We use the $N=3$ effective-mode parameters of
Fig.~\ref{fig:correlation-reconstruction}, with $D=8$ for each mode.
The simulation covers $0\leq\Omega_ct\leq10$ using
$N_L=800$ Lindblad propagation steps, with
$\Omega_c\Delta t=0.0125$.
Results are recorded every two propagation steps.
Each propagation step uses a second-order Trotter formula
with $N_T=1$, and the coherence is estimated using
$M=10000$ samples.

\begin{figure}[!t]
\centering
\includegraphics[width=\linewidth]{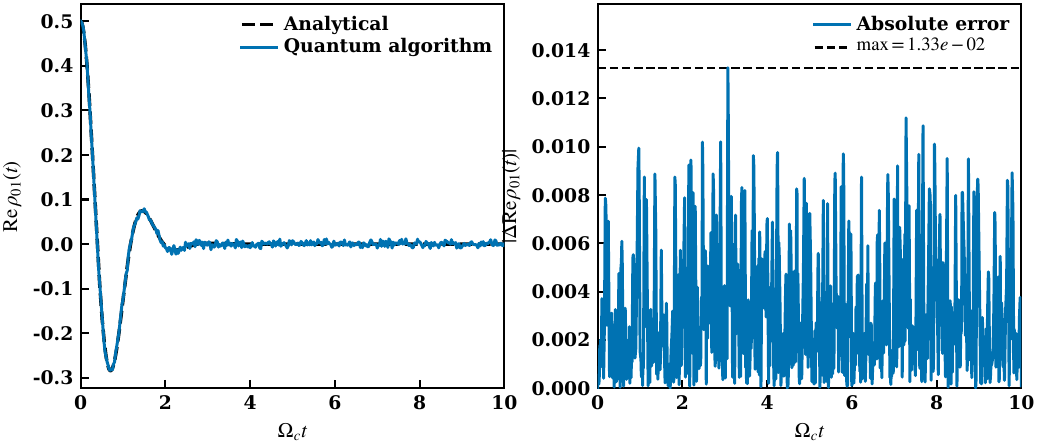}
\caption{Quantum simulation of spin-boson coherence dynamics
at $\beta\Omega_c=1$.
The left panel compares the quantum-algorithm result
$\operatorname{Re}\rho_{01}^{\mathrm{QA}}(t)$
(blue solid line) with the analytical solution
$\operatorname{Re}\rho_{01}^{\mathrm{ana}}(t)$
(black dashed line).
The right panel shows the pointwise absolute error
$\epsilon_{\mathrm{Re}}(t)=
|\operatorname{Re}\rho_{01}^{\mathrm{QA}}(t)
-\operatorname{Re}\rho_{01}^{\mathrm{ana}}(t)|$,
evaluated after interpolating the quantum-algorithm result
to the analytical time grid.
The horizontal black dashed line marks the maximum error,
$\epsilon_{\mathrm{Re}}^{\max}=1.3263\times10^{-2}$.}
\label{fig:benchmark-dynamics}
\end{figure}

Figure~\ref{fig:benchmark-dynamics} shows close agreement
between the simulated and analytical real coherence.
The pointwise absolute error is of order $10^{-3}$ at most
times, with a maximum of $1.3263\times10^{-2}$.
These results validate the combined effective-environment
construction and quantum propagation for this benchmark:
three auxiliary modes are sufficient to reproduce the
system's coherence dynamics in the finite-temperature
environment over the tested interval, without explicitly
simulating the full bath continuum.
\subsection{Quantum-algorithm errors and convergence}
\label{subsec:quantum-algorithm-errors}

With the effective-environment parameters and Fock cutoffs fixed,
we assess the errors introduced by quantum propagation.
These comprise Lindblad time-discretization error,
Trotter--Suzuki decomposition error, and finite-sampling error.
We first examine the two discretization errors without
finite-sampling noise, then consider sampling separately.

\subsubsection{Discretization errors}

We use the zero-temperature ($\beta\to\infty$) spin-boson model
for these tests because its coherence oscillations remain
visible over the simulation interval.
The effective-mode parameters are fitted to the zero-temperature
correlation function and listed in
Table~\ref{tab:spin-boson-zero-temp-modes}.
We keep these parameters and the initial state fixed,
with local Fock cutoff $D=8$ for each auxiliary mode.
All comparisons use the same finite-dimensional effective
Lindblad model, so environmental reconstruction and Fock
truncation do not enter the measured propagation differences.

For total evolution time $T_{\mathrm{evo}}$, we use $N_L$
Lindblad propagation steps of duration
\begin{equation}
\Delta t=\frac{T_{\mathrm{evo}}}{N_L}.
\label{eq:results-lindblad-step}
\end{equation}

When a Trotter--Suzuki formula is used, each
$\widetilde{\hat U}_{\Delta t}$ is approximated by $N_T$ Trotter
slices. The algorithmic ancilla is reset after the complete
$N_T$-slice sequence of each Lindblad propagation step.

\paragraph{Trotter--Suzuki decomposition error.}

\begin{figure}[t]
\centering
\includegraphics[width=\linewidth]{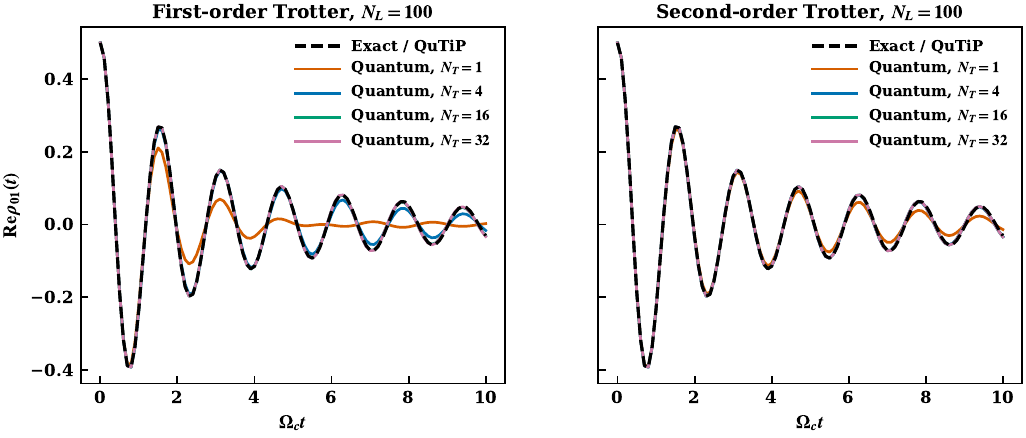}
\caption{Effect of Trotter--Suzuki order and slice number
$N_T$ on $\operatorname{Re}\rho_{01}(t)$ at zero temperature
and fixed $N_L=100$.
The left and right panels use first- and second-order
decompositions, respectively.
The black dashed line is the direct numerical solution
of the same finite-dimensional $S+R$ Lindblad equation,
and the colored solid lines are the product-formula results.}
\label{fig:trotter-dynamics}
\end{figure}

Figure~\ref{fig:trotter-dynamics} compares the coherence
dynamics obtained using first- and second-order product
formulas at fixed $N_L=100$.
The second-order curves become close at the plotted
resolution as $N_T$ increases, indicating reduced sensitivity
to the Trotter slice number.
The direct Lindblad solution provides a reference for the
overall propagation accuracy; differences from this reference
can contain both Trotter and Lindblad time-discretization errors.

To isolate the Trotter error, we compare the product-formula
results with matrix-exponential propagation at the same
$N_L$ and define the final-time complex-coherence error
\begin{equation}
\epsilon_{\mathrm T}^{(r)}(N_T)=
\left|
\rho_{01}^{(r)}(T_{\mathrm{evo}};N_T)
-\rho_{01}^{\mathrm{expm}}(T_{\mathrm{evo}})
\right|,
\label{eq:results-trotter-error}
\end{equation}
where $r=1,2$ denotes the product-formula order, and
$\rho_{01}^{\mathrm{expm}}$ is obtained by evaluating
each dilated unitary with a matrix exponential.

\begin{figure}[t]
\centering
\includegraphics[width=\linewidth]{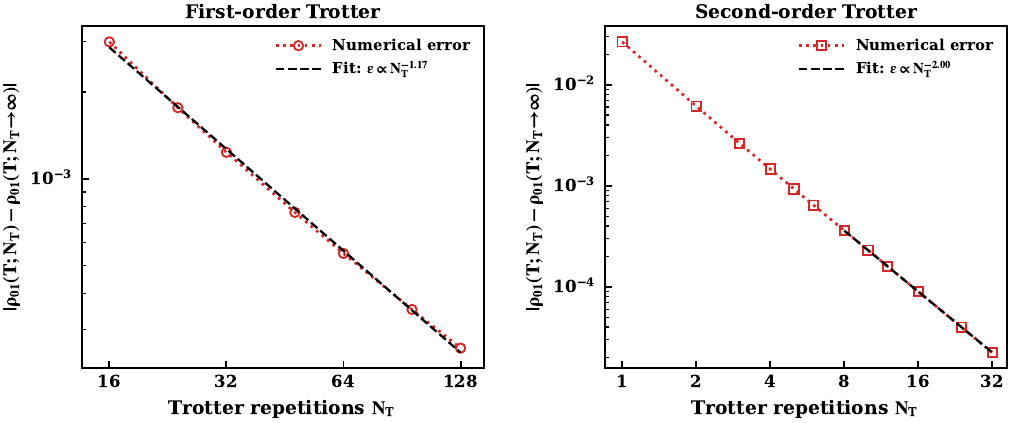}
\caption{Final-time complex-coherence errors of first-
and second-order Trotter product formulas versus $N_T$,
shown in the left and right panels, respectively.
The errors are defined by Eq.~\eqref{eq:results-trotter-error}
using matrix-exponential propagation at the same
$N_L=100$ as the reference.
The total evolution time is $T_{\mathrm{evo}}=10$.
Circles show numerical errors and dashed lines show
power-law fits.}
\label{fig:trotter-error-scaling-main}
\end{figure}

The final-time Trotter error decreases as $N_T$ increases.
For the second-order formula, fitting over
$N_T=8,10,12,16,24,32$ gives
$\epsilon_{\mathrm T}^{(2)}\propto N_T^{-2.003}$.
For the first-order formula, fitting over
$N_T=16,24,32,48,64,96,128$ gives
$\epsilon_{\mathrm T}^{(1)}\propto N_T^{-1.174}$.
These rates are consistent with second-order and approximately
first-order convergence over the tested ranges.
The results show that the unitary-implementation error can
be reduced independently of the Lindblad propagation
step size, with second-order decomposition giving faster
convergence in $N_T$.

\paragraph{Euler--Maruyama time discretization.}

To isolate the Lindblad time-discretization error, we implement
each dilated unitary using a matrix exponential and vary $N_L$
at fixed $T_{\mathrm{evo}}$.
We compare the resulting dynamics with the direct numerical
solution of the same finite-dimensional Lindblad equation,
defining the final-time real-coherence error as
\begin{equation}
\epsilon_{\mathrm{EM}}(N_L)=
\left|
\operatorname{Re}\rho_{01}^{\mathrm{expm}}
(T_{\mathrm{evo}};N_L)
-\operatorname{Re}\rho_{01}^{\mathrm{ref}}(T_{\mathrm{evo}})
\right|.
\label{eq:results-weak-error}
\end{equation}

\begin{figure}[t]
\centering
\includegraphics[width=0.50\linewidth]{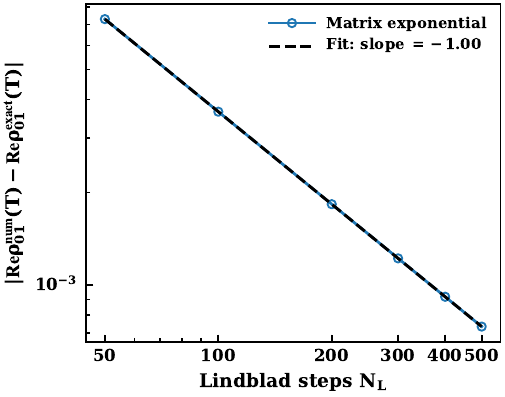}
\caption{Euler--Maruyama time-discretization error versus
$N_L$ at zero temperature and $T_{\mathrm{evo}}=10$.
The error is defined in Eq.~\eqref{eq:results-weak-error}.
Circles show numerical results and the black dashed line
shows a power-law fit.}
\label{fig:weak-error-scaling-main}
\end{figure}

Figure~\ref{fig:weak-error-scaling-main} shows that the error
decreases from $7.296\times10^{-3}$ to approximately
$7.34\times10^{-4}$ as $N_L$ increases from 50 to 500.
The fitted scaling,
$\epsilon_{\mathrm{EM}}\propto N_L^{-0.9974}$,
is equivalent to
$\epsilon_{\mathrm{EM}}\propto\Delta t^{0.9974}$
at fixed $T_{\mathrm{evo}}$, consistent with the expected
first-order convergence.
Together with the Trotter tests, this result demonstrates
that the two propagation errors can be assessed and reduced
separately by adjusting $N_T$ and $N_L$.
\subsubsection{Sampling error: time-resolved behavior and final-time scaling}

We assess finite-sampling error using the zero-temperature
three-mode parameters in
Table~\ref{tab:spin-boson-zero-temp-modes},
with $D=4$, $N_L=50$, and second-order Trotter decomposition
using $N_T=4$ slices per Lindblad propagation step.
For each sample number $M=10,100,1000,10000$, we perform
$N_{\mathrm{rep}}=10$ independent runs, each using $M$
sampled realizations to estimate the coherence.
Each measurement basis uses $M$ sampled realizations.
The reference is obtained by deterministic density-matrix
propagation of the same Trotterized Stinespring channel.
The comparison therefore isolates finite-sampling error
at fixed model and discretization settings.

We define the mean pointwise absolute error as
\begin{equation}
\epsilon_M(t)=
\frac{1}{N_{\mathrm{rep}}}
\sum_{r=1}^{N_{\mathrm{rep}}}
\left|
\rho_{01}^{(M,r)}(t)-\rho_{01}^{\mathrm{den}}(t)
\right|,
\qquad N_{\mathrm{rep}}=10,
\label{eq:shot-error-time}
\end{equation}
where $\rho_{01}^{(M,r)}(t)$ is the coherence estimate
from run $r$, and $\rho_{01}^{\mathrm{den}}(t)$ is the
density-matrix reference.
The final-time error is $\epsilon_M(T_{\mathrm{evo}})$,
with $\Omega_cT_{\mathrm{evo}}=10$.

\begin{figure}[t]
\centering
\includegraphics[width=\textwidth]{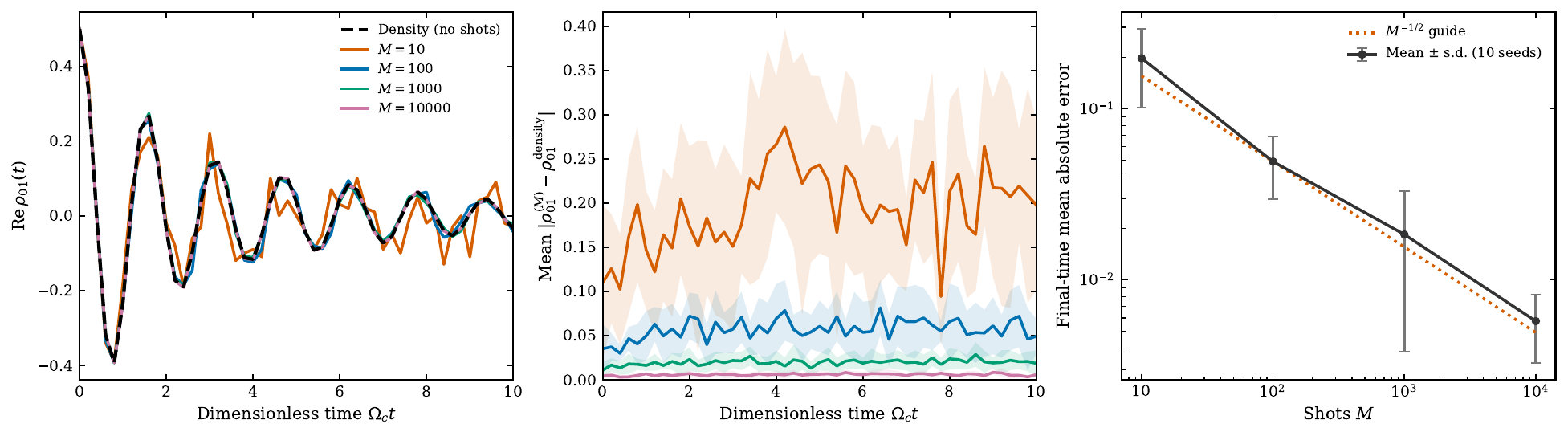}
\caption{Finite-sampling error in the zero-temperature
spin-boson model at $D=4$, $N_L=50$, and $N_T=4$
with second-order Trotter decomposition.
The left panel compares the real coherence averaged over
ten independent runs for each $M$ with the deterministic
density-matrix reference (black dashed line).
The middle panel shows the mean absolute error defined
in Eq.~\eqref{eq:shot-error-time}; shaded regions indicate
one sample standard deviation of the absolute errors
across the ten runs.
The right panel shows the final-time mean absolute error
and its sample standard deviation at $\Omega_ct=10$.
The dotted line is an $M^{-1/2}$ reference guide,
normalized to the result at $M=100$.
All panels use the same sampled data.}
\label{fig:shot-benchmark}
\end{figure}

Figure~\ref{fig:shot-benchmark} shows that increasing $M$
brings the sampled coherence closer to the density-matrix
reference and reduces both the mean absolute error and
run-to-run fluctuations.
The mean final-time absolute error decreases from
approximately $0.198$ at $M=10$ to $0.00575$ at $M=10000$.
For estimates based on $M$ independent sampled realizations,
the statistical error is expected to scale as $M^{-1/2}$,
and the final-time results are consistent with this trend.
Together with the discretization tests, these sampling results
provide separate numerical checks of propagation and sampling
accuracy.

\subsection{Two-state, two-mode pyrazine LVC model}
\label{subsec:pyrazine}

To demonstrate the framework's applicability to systems with
multiple coupled degrees of freedom, we consider nonadiabatic
dynamics near the $S_2/S_1$ conical intersection of pyrazine.
We adopt the two-state, two-mode linear vibronic coupling
(LVC) model and the independent Drude bath parameters of
Ref.~\cite{GuoGao2024Pyrazine}.
The effective environments are constructed by fitting
the target bath correlation functions.

The system Hamiltonian is
\begin{align}
\hat H_S={}&\sum_{k=1}^{2}E_k|k\rangle\langle k|
+\sum_{j=c,t}\omega_j
\left(\hat b_j^\dagger\hat b_j+\frac12\right)
+\sum_{k=1}^{2}\kappa_k\hat q_t|k\rangle\langle k|
\nonumber\\
&+\lambda_s\hat q_c
\left(|1\rangle\langle2|+|2\rangle\langle1|\right),
\qquad
\hat q_j=\frac{\hat b_j+\hat b_j^\dagger}{\sqrt2}.
\label{eq:pyz-lvc-hamiltonian}
\end{align}
Here $|1\rangle$ and $|2\rangle$ denote the $S_1$ and $S_2$
electronic states, respectively.
The tuning mode $\hat q_t$ changes their relative energies
through diagonal electronic-state coupling, while the coupling
mode $\hat q_c$ connects the two states and drives nonadiabatic
population transfer.
The molecular parameters are listed in
Table~\ref{tab:pyz-parameters}.

\begin{table}[t]
\caption{Molecular parameters of the two-state, two-mode
pyrazine LVC model, taken from Table I of
Ref.~\cite{GuoGao2024Pyrazine}.
All parameters are in $\mathrm{cm}^{-1}$.}
\label{tab:pyz-parameters}
\centering\setlength{\tabcolsep}{3pt}\begin{adjustbox}{max width=\linewidth}
\begin{tabular}{ccccccc}
\toprule
$E_1$ & $E_2$ & $\omega_c$ & $\omega_t$ &
$\kappa_1$ & $\kappa_2$ & $\lambda_s$\\
\midrule
31800 & 39000 & 952 & 597 & $-847$ & 1202 & 2110\\
\bottomrule
\end{tabular}
\end{adjustbox}
\end{table}

Each molecular vibrational mode couples to an independent
bosonic environment,
\begin{equation}
\hat H_{SB}=\sum_{j=c,t}\hat q_j\otimes\hat G_{E,j},
\qquad
J_j(\omega)=
\frac{2\lambda_j\gamma_j\omega}{\omega^2+\gamma_j^2}.
\label{eq:pyz-system-bath-coupling}
\end{equation}
The parameters $\lambda_j$ and $\gamma_j^{-1}$ set the bath
coupling strength and relaxation time.
We use $\lambda_c=\lambda_t=53\,\mathrm{cm}^{-1}$,
$\gamma_c=\gamma_t=106.16\,\mathrm{cm}^{-1}$,
and a bath temperature of $300\,\mathrm K$.
These parameters correspond to the $50\,\mathrm{fs}$
bath-relaxation case in Fig.~2 of
Ref.~\cite{GuoGao2024Pyrazine}.
We use the molecular coupling-mode frequency
$\omega_c=952\,\mathrm{cm}^{-1}$ as the energy unit.
The two baths have identical single-channel correlation
functions and are statistically independent.

Following Sec.~\ref{subsec:damped-oscillator-embedding},
we represent each bath by an independent chain of $N$
damped auxiliary oscillators.
To distinguish these modes from the molecular vibrations
$\hat b_j$, we denote mode $n$ in chain $j$ by $\hat d_{n,j}$.
The two chains use the same parameter values
$\{\Omega_n,g_n,\Gamma_n,c_n\}$.
The enlarged Hamiltonian is
\begin{align}
\hat H_{SR}={}&\hat H_S+
\sum_{j=c,t}\left[
\sum_{n=1}^{N}\Omega_n\hat d_{n,j}^\dagger\hat d_{n,j}
+\sum_{n=1}^{N-1}g_n
\left(
\hat d_{n,j}\hat d_{n+1,j}^\dagger+
\hat d_{n,j}^\dagger\hat d_{n+1,j}
\right)\right]
\nonumber\\
&+\sum_{j=c,t}\hat q_j\otimes
\sum_{n=1}^{N}
\left(c_n\hat d_{n,j}+c_n^*\hat d_{n,j}^\dagger\right).
\label{eq:pyz-embedded-hamiltonian}
\end{align}
Its dynamics obeys
\begin{equation}
\frac{d\rho_{SR}}{dt}
=-i[\hat H_{SR},\rho_{SR}]
+\sum_{j=c,t}\sum_{n=1}^{N}
\Gamma_n\mathcal D[\hat d_{n,j}]\rho_{SR}.
\label{eq:pyz-lindblad-equation}
\end{equation}
We apply the quantum propagation scheme of
Sec.~\ref{subsec:lindblad-quantum-simulation}
with $L=2N$ jump channels.

\begin{figure}[t]
\centering
\includegraphics[width=0.50\linewidth]{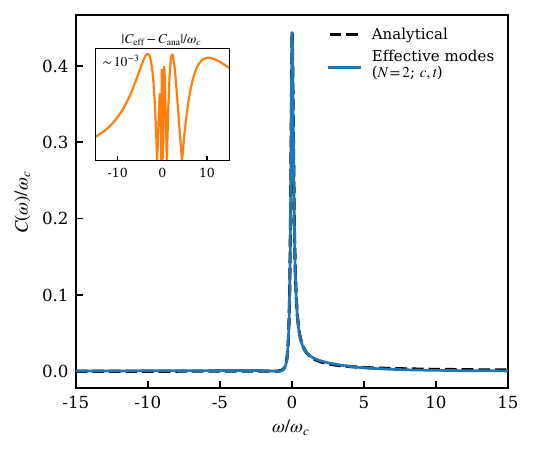}
\caption{Frequency-domain bath correlation function and
effective-mode reconstruction at $300\,\mathrm K$.
The black dashed line is the analytical Drude result
$C_{\mathrm{ana}}(\omega)/\omega_c$, and the blue solid line is
$C_{\mathrm{eff}}(\omega)/\omega_c$ reconstructed using $N=2$
effective modes.
A representative single-channel curve is shown because
the two independent baths have identical parameters.
The horizontal axis is $\omega/\omega_c$, with
$\omega_c=952\,\mathrm{cm}^{-1}$, and the vertical axis represents
$C(\omega)/\omega_c$.
The inset shows
$|C_{\mathrm{eff}}(\omega)-C_{\mathrm{ana}}(\omega)|/\omega_c$.}
\label{fig:pyz-correlation-reconstruction}
\end{figure}

Each chain contains $N=2$ effective modes, giving
$N_{\mathrm{pm}}=4$ in total.
Their fitted parameters are listed in
Table~\ref{tab:pyz-effective-modes}.
Figure~\ref{fig:pyz-correlation-reconstruction} compares
the reconstructed frequency-domain correlation function
with the analytical finite-temperature Drude result.
We express the frequency-domain correlation function as
$C(\omega)/\omega_c$.
Over $-15\leq\omega/\omega_c\leq15$, the maximum pointwise
absolute error in this dimensionless quantity is
$1.315\times10^{-3}$, and its absolute error integrated
over $\omega/\omega_c$ is $0.02544$.
These results show that two effective modes per channel
provide an accurate reconstruction over the frequency
interval considered, supplying a compact environmental
representation for the subsequent dynamical simulation.

We monitor the electronic-state populations
\begin{equation}
P_k(t)=\operatorname{Tr}\!\left[
(|k\rangle\langle k|\otimes \hat I)\rho_{SR}(t)
\right],\qquad k=1,2.
\label{eq:pyz-population}
\end{equation}
The electronic state is initially prepared in $S_2$,
the two molecular vibrations in the ground states of
their harmonic-oscillator bases, and both auxiliary
chains in vacuum. The initial state is the product
of these components.

The molecular coupling and tuning modes have local
Fock cutoff dimensions $D_c$ and $D_t$, respectively.
We compare $D_c=D_t=8$ and $D_c=D_t=16$, using
5000 and 10000 samples, respectively.
In each auxiliary chain, the two effective modes retain
$D_1=2$ and $D_2=4$ Fock levels, as listed in
Table~\ref{tab:pyz-effective-modes}.

We propagate the system to $300\,\mathrm{fs}$ using
$N_L=1200$ Lindblad propagation steps of
$\Delta t=0.25\,\mathrm{fs}$ and record results every
two steps.
Each propagation step uses a second-order Trotter
formula with $N_T=1$.
The final time corresponds to $\omega_ct\simeq53.86$.

\begin{figure}[t]
\centering
\includegraphics[width=0.55\linewidth]{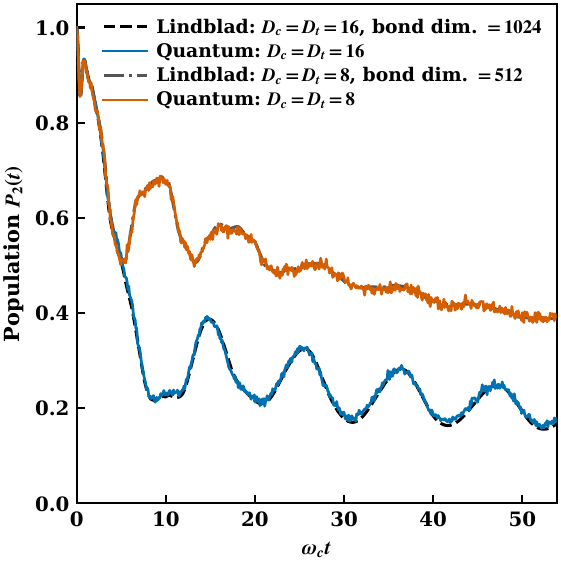}
\caption{Comparison of the $S_2$ population $P_2(t)$
in pyrazine.
For molecular cutoffs $D_c=D_t=16$, the black dashed line
is the Lindblad--MPS reference with maximum bond dimension
1024, and the blue solid line is the quantum-circuit result
with 10000 samples.
For $D_c=D_t=8$, the gray dash-dotted and orange solid lines
show the corresponding Lindblad--MPS reference with maximum
bond dimension 512 and the quantum-circuit result with
5000 samples.
Each comparison uses the same effective-environment model
and local cutoffs.
The horizontal axis is dimensionless time $\omega_ct$.}
\label{fig:pyrazine-dynamics}
\end{figure}

Figure~\ref{fig:pyrazine-dynamics} shows that the quantum-circuit
results reproduce the principal population dynamics obtained
with Lindblad--MPS for the same effective-environment model
under both molecular cutoff settings.
The bond-dimension dependence of the $D_c=D_t=16$ MPS reference
is examined in Appendix~\ref{app:bond-dimension}.
These results demonstrate that the framework accommodates
coupled electronic and vibrational degrees of freedom and
multiple independent environmental channels within the same
quantum propagation scheme. Together with the resource analysis
below, this example supports its extension to larger molecular
open systems through compact quantum encoding, without
explicitly storing the full enlarged-system density matrix.
\subsection{Quantum resources}
\label{subsec:quantum-resources}

We express the quantum resources in terms of the total
effective-mode number $N_{\mathrm{pm}}$ and the local Fock
cutoff dimension $D$.
For resource scaling, we consider a common cutoff $D=2^q$
for all effective modes, with each mode encoded separately
in $q$ qubits.
In the loss-only Lindblad model used here, each mode contributes
one jump operator, giving $L=N_{\mathrm{pm}}$.
The Stinespring ancilla therefore requires
$p=\lceil\log_2(N_{\mathrm{pm}}+1)\rceil$ qubits,
and the total logical-qubit count is
\begin{equation}
n_{\mathrm{tot}}
=n_S+N_{\mathrm{pm}}q+
\left\lceil\log_2(N_{\mathrm{pm}}+1)\right\rceil.
\label{eq:resource-qubits}
\end{equation}
Here $n_S=1$ for the spin-boson model.
For the two-state, two-mode LVC model with molecular
cutoffs $D_c,D_t$,
$n_S=1+\lceil\log_2D_c\rceil+\lceil\log_2D_t\rceil$.
For unequal effective-mode cutoffs $D_n$, the environmental
contribution $N_{\mathrm{pm}}q$ is replaced by
$\sum_{n=1}^{N_{\mathrm{pm}}}\lceil\log_2D_n\rceil$.

We next count the distinct nonzero Pauli strings in the
one-step dilation generator $\widetilde{\hat H}$ of
Eq.~\eqref{eq:dilation-generator}, after combining identical
strings, and denote this count by $K(\widetilde{\hat H})$.
Let $a=2^{\lceil\log_2(N_{\mathrm{pm}}+1)\rceil}$ be the
computational-basis dimension of the ancilla register,
and let $\kappa$ be the number of nonempty independent
environmental chains.
For the chain structure and binary encoding used here,
with $\operatorname{Re}c_n\neq0$ and
$\operatorname{Im}c_n\neq0$, the exact count under the
conditions specified in Appendix~\ref{app:resource-counting} is
\begin{equation}
\begin{aligned}
K(\widetilde{\hat H})=a\Bigg[
&1+K_S+N_{\mathrm{pm}}q
+\frac{N_{\mathrm{pm}}-\kappa}{2}D^2q^2\\
&+Dq\sum_{j=1}^{\kappa}N_jK(\hat A_{S,j})
+\frac{N_{\mathrm{pm}}Dq}{2}
\Bigg].
\end{aligned}
\label{eq:resource-pauli-count}
\end{equation}
Here $K_S$ counts the nonidentity Pauli terms in the
system Hamiltonian, $N_j$ is the number of modes in
chain $j$, and $K(\hat A_{S,j})$ counts the nonzero Pauli
terms of its system coupling operator.
At fixed local cutoff, system operator structure, and
number of environmental chains,
$K(\widetilde{\hat H})=O(N_{\mathrm{pm}}^2)$.
At fixed $N_{\mathrm{pm}}$ and system operator structure,
a nonzero intrachain coupling gives the leading cutoff
scaling $D^2(\log_2D)^2$.

\begin{figure}[t]
\centering
\includegraphics[width=\linewidth]{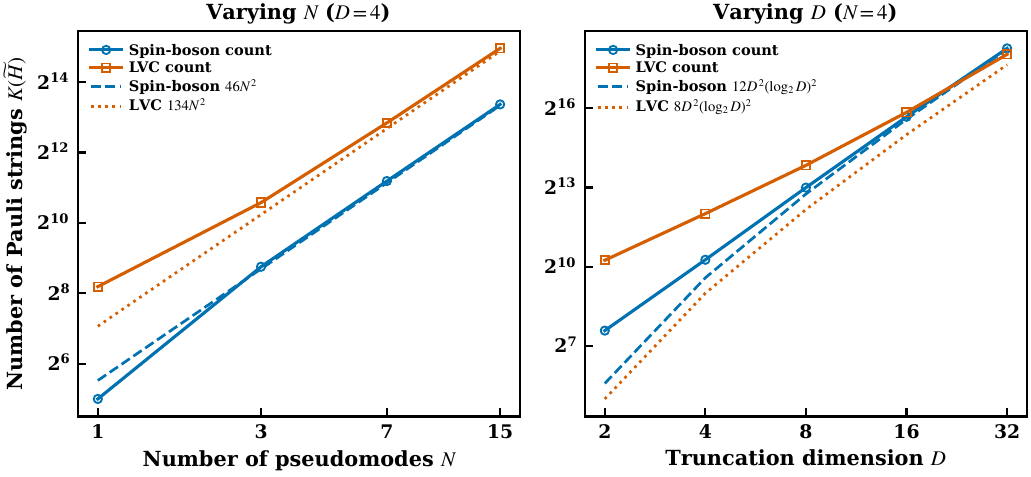}
\caption{Pauli-string count of the one-step dilation generator.
The left panel fixes $D=4$ and varies
$N_{\mathrm{pm}}=1,3,7,15$.
In the LVC scan, the $c$ and $t$ environmental chains
contain $\lceil N_{\mathrm{pm}}/2\rceil$ and
$\lfloor N_{\mathrm{pm}}/2\rfloor$ modes, respectively.
The right panel fixes $N_{\mathrm{pm}}=4$ and varies
$D=2,4,8,16,32$.
The molecular cutoffs are fixed at $D_c=D_t=8$.
Blue circles and orange squares show the Pauli counts
for the spin-boson and LVC models, respectively;
the corresponding lines show the analytical leading terms:
$46N_{\mathrm{pm}}^2$ and $134N_{\mathrm{pm}}^2$ in the
left panel, and $12D^2(\log_2D)^2$ and
$8D^2(\log_2D)^2$ in the right panel.
Both axes use base-two logarithmic scales.
The leading coefficients are derived in
Appendix~\ref{app:resource-counting}.}
\label{fig:resource-scaling}
\end{figure}

Figure~\ref{fig:resource-scaling} shows that the Pauli counts
approach the analytical leading terms as the mode number
or cutoff increases.
Subleading contributions remain visible for the LVC model
over the tested cutoff range.
At $N_{\mathrm{pm}}=15$ and $D=4$,
Eq.~\eqref{eq:resource-qubits} gives 35 and 41 logical qubits
for the spin-boson and LVC models, respectively.
At $N_{\mathrm{pm}}=4$ and $D=32$, the corresponding
counts are 24 and 30.
These scans use a common cutoff for all effective modes;
the pyrazine dynamics instead uses cutoffs
$D_1=2$ and $D_2=4$ in each environmental chain.

These results establish logarithmic qubit dependence on
the local cutoff and polynomial growth of the
dilation-generator size with the cutoff and effective-mode
number, at fixed system operator structure and number
of environmental chains.
The Pauli count characterizes the generator structure;
the total circuit cost additionally depends on
coefficient magnitudes, Hamiltonian-simulation accuracy,
the number of propagation steps, and sampling requirements.

\section{Conclusions}
To use the ability of quantum computing to encode high-dimensional many-body states compactly, we develop a non-Markovian simulation algorithm that combines an effective-environment representation with Lindblad quantum propagation. Directly implementing non-Markovian dynamics in quantum circuits requires additional encoding of environmental memory. Approaches based on path integrals, generalized quantum master equations, or hierarchical equations of motion may also introduce substantial resource costs associated with historical information, auxiliary spaces, sampling, and measurement. Compact quantum encoding of the state alone therefore does not guarantee efficient simulation. Meanwhile, advances in Lindblad quantum algorithms have provided propagation methods for Markovian dynamics with explicit error and resource analyses. Using an effective-mode representation, we convert environmental memory into the explicit dynamics of auxiliary modes, thereby reformulating the non-Markovian problem as Markovian evolution of an enlarged system. Quantum propagation is then implemented through Stinespring dilation without stepwise postselection. This combination allows non-Markovian simulation to benefit from existing advances in Lindblad quantum algorithms while avoiding the cumulative decrease in success probability caused by stepwise postselection.

Using the spin-boson model, we assess the dynamical accuracy and error convergence of the combined algorithm. Theoretical resource analysis and explicit Pauli counts establish that, at fixed system operator structure and number of environmental channels, the qubit requirements and the Pauli-term count of the one-step dilation generator grow at most polynomially with the effective-mode number and local Fock cutoff dimension. Application to pyrazine extends the framework to nonadiabatic dynamics involving electronic states, intramolecular vibrations, and multiple independent environments, demonstrating its potential for more complex molecular open systems.

\medskip
\noindent\textit{Note added.}
During the preparation of this manuscript, we became aware of two
related preprints by Cainelli and Kurashige \cite{Cainelli2026}
and Ye et al.~\cite{Ye2026}, who independently explored quantum
algorithms for non-Markovian dynamics using coupled Lindblad
pseudomodes.
Cainelli and Kurashige developed a quantum-trajectory approach
with particular emphasis on circuit optimization and fault-tolerant
resource estimation.
Ye et al.\ employed a closely related quantum propagation scheme
based on the Lindblad simulation algorithm of Ding et al.
\cite{PRXQuantum.5.020332} and systematically analyzed the errors
associated with bosonic truncation and quantum-circuit implementation.
The present work complements these studies by investigating the
reconstruction of continuous bath correlation functions using
optimized oscillator chains, examining the effects of finite
sampling, and deriving analytical expressions for the Pauli-string
count as a function of both the number of pseudomodes and the
local Fock cutoff dimension.
Furthermore, we demonstrate the applicability of the algorithm
to nonadiabatic molecular dynamics through a conical intersection
in pyrazine.

\newpage
\appendix

\section{Numerical procedure for exponential decomposition and inversion of effective-mode parameters}
\label{app:inverse_workflow}

The effective-mode environmental representation and chain construction follow the framework of Ref.~\cite{PhysRevA.101.052108}. The exponential decomposition, matrix-pencil extraction, and staged numerical optimization below are used to obtain the effective-mode parameters. We first construct a reference bath correlation function from a continuous spectral density, then obtain a finite set of target poles and weights from an exponential expansion, and finally invert a structured chain model to obtain effective-mode parameters. The resulting model is mapped back to the frequency domain to check its approximation to the original environment:
\begin{equation}
J(\omega)\longrightarrow C_{\mathrm{exact}}(t)
\longrightarrow\{\lambda_k^{\mathrm{tar}},w_k^{\mathrm{tar}}\}_{k=1}^{N}
\longrightarrow\left(\{\Omega_n,\Gamma_n,c_n\}_{n=1}^{N},
\{g_n\}_{n=1}^{N-1}\right)
\longrightarrow C_{\mathrm{inv}}(\omega).
\label{eq:overall_workflow}
\end{equation}

\subsection{Finite exponential expansion}

We approximate the continuous bath correlation function by
\begin{equation}
C_{\mathrm{exact}}(t)\approx C_N(t)=
\sum_{k=1}^{N}w_k^{\mathrm{tar}}
\exp(\lambda_k^{\mathrm{tar}}t),
\label{eq:expansion}
\end{equation}
where $\lambda_k^{\mathrm{tar}}$ and $w_k^{\mathrm{tar}}$ are complex poles and weights. Numerically, the matrix-pencil method extracts the poles; least squares at fixed poles then determines the weights.
The finite exponential expansion supplies a target pole structure; it is not itself the final effective-environment parameter set.

\subsection{Inversion of structured effective-mode parameters}

With $\{\lambda_k^{\mathrm{tar}},w_k^{\mathrm{tar}}\}$ as targets, we construct a nearest-neighbor coupling matrix for $N$ effective modes:
\begin{equation}
M=
\begin{pmatrix}
\alpha_1&-ig_1&0&\cdots\\
-ig_1&\alpha_2&-ig_2&\cdots\\
0&-ig_2&\alpha_3&\ddots\\
\vdots&\vdots&\ddots&\ddots
\end{pmatrix},
\qquad
\alpha_n=-\frac{\Gamma_n}{2}-i\Omega_n.
\label{eq:effective_matrix}
\end{equation}
$\Omega_n$ is the frequency of mode $n$, $\Gamma_n$ its damping rate, and $g_n$ its coupling to the neighboring mode. Following Appendix A of Ref.~\cite{PhysRevA.101.052108}, we consider the case of distinct eigenvalues, for which $M$ is diagonalizable. Its eigendecomposition,
\begin{equation}
M=S\Lambda S^{-1},
\qquad
\Lambda=\operatorname{diag}(
\lambda_1^{\mathrm{inv}},\ldots,\lambda_N^{\mathrm{inv}}),
\end{equation}
gives the poles of the structured effective environment. The positive damping rates $\Gamma_n>0$ ensure $\operatorname{Re}\lambda_k^{\mathrm{inv}}<0$. For complex coupling vector $\mathbf c=(c_1,\ldots,c_N)^{\mathrm T}$, the corresponding weights are
\begin{equation}
w_k^{\mathrm{inv}}=
\left(S^{\mathrm T}\mathbf c\right)_k
\left(S^{-1}\mathbf c^*\right)_k.
\end{equation}
The parameters are optimized through pole matching,
joint pole-and-weight matching, and joint refinement of the
time- and frequency-domain correlation functions.
This yields $N$ frequencies, damping rates, and system--mode
couplings, together with $N-1$ neighboring-mode couplings.

\subsection{Correlation reconstruction and error assessment}

From the inverted poles and weights we reconstruct
\begin{equation}
C_{\mathrm{inv}}^{(N)}(\omega)=
\sum_{k=1}^{N}\left[
-\frac{w_k^{\mathrm{inv}}}{\lambda_k^{\mathrm{inv}}+i\omega}
-\frac{(w_k^{\mathrm{inv}})^*}
{(\lambda_k^{\mathrm{inv}})^*-i\omega}\right].
\label{eq:inverse_frequency}
\end{equation}
We compare the reconstructed correlation function directly with
$C_{\mathrm{exact}}(\omega)$ using the pointwise and integrated
absolute errors defined in Eqs.~\eqref{eq:correlation-error}
and~\eqref{eq:frequency-l1-error}.
Repeating the procedure for different $N$ assesses the dependence
of reconstruction accuracy on the effective-mode number.

\section{Parameters used for correlation reconstruction and the pyrazine example}
\label{app:mode-parameters}

Table~\ref{tab:spin-boson-effective-modes} lists the three effective-mode parameter sets used in Fig.~\ref{fig:correlation-reconstruction}. For the spin-boson example, $k_{\mathrm B}\mathcal T=\Omega_c$ ($\beta\Omega_c=1$), and $\Omega_n$, $g_n$, $\Gamma_n$, and the complex coupling $c_n$ are in units of $\Omega_c$. The parameter $g_n$ couples modes $n$ and $n+1$, so it does not apply to the final mode. The $N=3$ set is also used in the dynamical benchmark of Fig.~\ref{fig:benchmark-dynamics}.

\begin{table}[htbp]
\caption{Effective-mode parameters used for $N=3,4,5$ in Fig.~\ref{fig:correlation-reconstruction} at $\beta\Omega_c=1$. Frequencies, neighboring-mode couplings, damping rates, and system--mode couplings are in units of $\Omega_c$; a dash indicates that the terminal mode has no next-mode coupling.}
\label{tab:spin-boson-effective-modes}
\centering\setlength{\tabcolsep}{3pt}\begin{adjustbox}{max width=\linewidth}
\begin{tabular}{cccccc}
\toprule
$N$ & $n$ & $\Omega_n/\Omega_c$ & $g_n/\Omega_c$ & $\Gamma_n/\Omega_c$ & $c_n/\Omega_c$ \\
\midrule
3 & 1 & $1.112427203$ & $1.973865322$ & $7.102502836$ & $-0.226652988+0.103281747i$ \\
  & 2 & $0.486191079$ & $0.465271594$ & $1.494761\times10^{-17}$ & $-1.130863393+0.558103586i$ \\
  & 3 & $-0.002600208$ & --- & $9.766821\times10^{-5}$ & $0.079848310+0.820179078i$ \\
4 & 1 & $1.120097428$ & $5.222142146$ & $19.142799299$ & $-0.106161153+0.029588642i$ \\
  & 2 & $1.206176764$ & $1.799705615$ & $5.446353\times10^{-6}$ & $0.210960735-0.051180056i$ \\
  & 3 & $0.530598002$ & $0.496911582$ & $1.067972\times10^{-17}$ & $1.168361107-0.373904975i$ \\
  & 4 & $0.045303092$ & --- & $1.289038\times10^{-5}$ & $-0.006491117-0.855723229i$ \\
5 & 1 & $1.335255983$ & $0.883623659$ & $3.969560854$ & $-0.028019986+0.006632392i$ \\
  & 2 & $0.912257225$ & $4.146850239$ & $12.884831814$ & $-0.041325787+0.031326882i$ \\
  & 3 & $1.000912106$ & $1.634934470$ & $0.144468010$ & $0.251255526-0.089193503i$ \\
  & 4 & $0.416306524$ & $0.417237700$ & $0.010928544$ & $1.138342209-0.592257344i$ \\
  & 5 & $0.029964141$ & --- & $0.011589161$ & $-0.159209683-0.740051244i$ \\
\bottomrule
\end{tabular}
\end{adjustbox}
\end{table}

The zero-temperature algorithm-error tests use a different $N=3$ parameter set, listed in Table~\ref{tab:spin-boson-zero-temp-modes}. The table contains environmental-model parameters only. Local Fock cutoff is $D=8$ for discretization tests and $D=4$ for sampling tests; each uses a numerical reference with the corresponding cutoff.
\begin{table}[htbp]
\caption{The $N=3$ effective-mode parameters used in zero-temperature spin-boson algorithm-error tests. All dimensional parameters are in units of $\Omega_c$; the terminal mode has no next-mode coupling.}
\label{tab:spin-boson-zero-temp-modes}
\centering\setlength{\tabcolsep}{3pt}\begin{adjustbox}{max width=\linewidth}
\begin{tabular}{ccccc}
\toprule
$n$ & $\Omega_n/\Omega_c$ & $g_n/\Omega_c$ & $\Gamma_n/\Omega_c$ & $c_n/\Omega_c$ \\
\midrule
1 & $1.849266651$ & $1.229188044$ & $2.876792972$ & $0.229277477+0.150306421i$ \\
2 & $1.290203562$ & $0.447781289$ & $1.622488\times10^{-4}$ & $0.576781445+0.392124276i$ \\
3 & $0.395125675$ & --- & $1.608589\times10^{-7}$ & $0.505250931+0.357442679i$ \\
\bottomrule
\end{tabular}
\end{adjustbox}
\end{table}

Table~\ref{tab:pyz-effective-modes} gives the effective-mode parameters independently inverted here from the target pyrazine environmental correlation function, not environmental decomposition parameters from Ref.~\cite{GuoGao2024Pyrazine}. Each independent channel $c,t$ uses $N=2$ effective modes. The chains have equal numerical parameter values but independent mode operators. Parameters are made dimensionless using $\omega_c=952\,\mathrm{cm}^{-1}$; $g_1$ couples the two modes and $g_2$ does not apply. The local Fock cutoff $D_n$ is used for dynamical simulation, not for frequency-domain reconstruction of the untruncated environmental correlation function.
\begin{table}[htbp]
\caption{The $N=2$ effective-mode parameters in each independent pyrazine environmental channel. $\Omega_n$, $g_n$, $\Gamma_n$, and $c_n$ are in units of $\omega_c$; $D_n$ is the dimensionless local Fock cutoff.}
\label{tab:pyz-effective-modes}
\centering\setlength{\tabcolsep}{3pt}\begin{adjustbox}{max width=\linewidth}
\begin{tabular}{cccccc}
\toprule
$n$ & $\Omega_n/\omega_c$ & $g_n/\omega_c$ & $\Gamma_n/\omega_c$ & $c_n/\omega_c$ & $D_n$ \\
\midrule
1 & $1.191948257$ & $0.684315145$ & $7.789304318$ & $-0.087313361+0.064947627i$ & 2 \\
2 & $0.036118904$ & --- & $1.810215397\times10^{-5}$ & $-0.128724240+0.096158262i$ & 4 \\
\bottomrule
\end{tabular}
\end{adjustbox}
\end{table}
\newpage
\section{Dependence of the Lindblad--MPS reference on bond dimension}
\label{app:bond-dimension}

\begin{figure}[!ht]
\centering
\includegraphics[width=0.65\columnwidth]{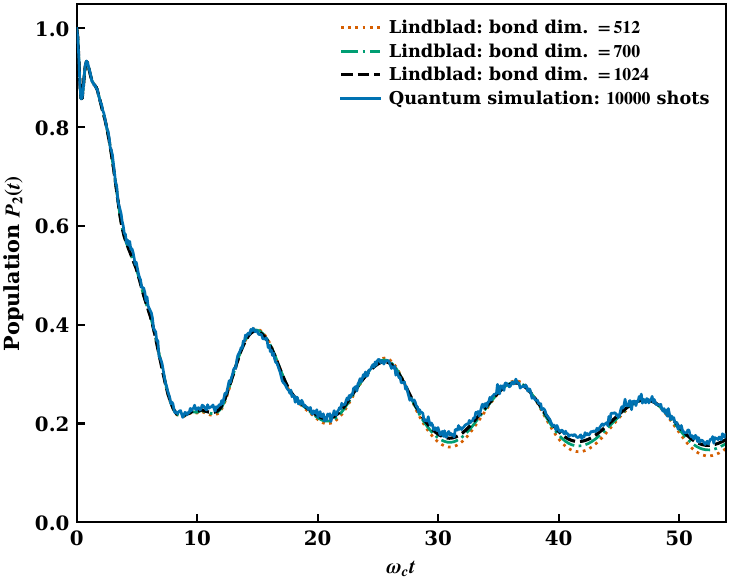}
\caption{Dependence of Lindblad--MPS results for pyrazine on bond dimension. At fixed $D_c=D_t=16$, the $S_2$ populations obtained with maximum MPS bond dimensions $\chi=512$ (orange dotted), 700 (green dash-dotted), and 1024 (black dashed) are compared with a classically simulated quantum-circuit result using 10000 samples (blue solid). The horizontal axis is dimensionless time $\omega_ct$ and the vertical axis is dimensionless population $P_2(t)$. The curves cover $0\leq\omega_ct\leq53.86$.}
\label{fig:app-bond-convergence}
\end{figure}
Appendix Fig.~\ref{fig:app-bond-convergence} examines the dependence of the Lindblad--MPS reference on bond dimension. Over $\chi=512,700,1024$, increasing $\chi$ brings the population curve closer to the quantum-circuit simulation. After interpolating the circuit curve onto the MPS time grid, the maximum pointwise population differences are $3.82\times10^{-2}$, $2.61\times10^{-2}$, and $1.91\times10^{-2}$, respectively. Thus increasing bond dimension reduces the difference between the two calculations in this example.
\newpage
\section{Pauli-string counting for the dilation Hamiltonian}
\label{app:resource-counting}

Let $\kappa$ be the number of nonempty independent environmental
chains, with $N_j$ modes in chain $j$, and let
$N_{\mathrm{pm}}=\sum_{j=1}^{\kappa}N_j$.
We use $j$ to label environmental channels, $n$ to label
auxiliary modes, and $\ell$ to label jump operators.
In the loss-only model, each auxiliary mode contributes one
jump operator, so $L=N_{\mathrm{pm}}$.
Encoding the algorithmic ancilla states
$|0\rangle_A,\ldots,|N_{\mathrm{pm}}\rangle_A$ requires
\begin{equation}
p=\left\lceil\log_2(N_{\mathrm{pm}}+1)\right\rceil,
\qquad a=2^p.
\label{eq:app-ancilla-size}
\end{equation}
Here $a$ is the computational-basis dimension of the ancilla
register used in the Pauli expansion.
The one-step dilation generator is
\begin{equation}
\widetilde{\hat H}=
\sqrt{\Delta t}\,|0\rangle_A\langle0|\otimes \hat H_{SR}
+\sum_{\ell=1}^{N_{\mathrm{pm}}}
\left(
|\ell\rangle_A\langle0|\otimes \hat V_\ell
+|0\rangle_A\langle\ell|\otimes \hat V_\ell^\dagger
\right).
\label{eq:app-resource-dilation}
\end{equation}
We count distinct nonzero Pauli strings after combining
identical labels. For $\Delta t>0$, the scalar
$\sqrt{\Delta t}$ does not change their number.

Each auxiliary mode is truncated to $D=2^q$ Fock levels,
with $q\geq1$, and encoded in a separate $q$-qubit register.
Binary encoding gives
\begin{equation}
\hat b_D^\dagger \hat b_D=
\frac{D-1}{2}\hat I-\frac12\sum_{r=0}^{q-1}2^r\hat Z_r,
\qquad K(\hat b_D^\dagger \hat b_D)=q+1.
\label{eq:app-number-pauli}
\end{equation}
Thus each mode with nonzero frequency contributes $q$
nonidentity number-operator terms.
The identity contributions from all modes and from $\hat H_S$
are combined into one term.

The truncated annihilation operator is
\begin{equation}
\hat b_D=\sum_{m=1}^{D-1}\sqrt m\,|m-1\rangle\langle m|.
\label{eq:app-annihilation}
\end{equation}
Grouping the transitions by the binary carry position
$r=\nu_2(m)$, where $\nu_2(m)$ is the largest integer
$r$ such that $2^r$ divides $m$, gives $D$ nonzero Pauli
labels for each $r=0,\ldots,q-1$.
Different groups have different $\hat X/\hat Y$ positions and
therefore do not overlap, giving
\begin{equation}
K(\hat b_D)=Dq.
\label{eq:app-annihilation-count}
\end{equation}
Half of these labels have real coefficients and half
have purely imaginary coefficients.
Consequently,
\begin{equation}
K(\hat b_D+\hat b_D^\dagger)
=
K\!\left(i(\hat b_D-\hat b_D^\dagger)\right)
=\frac{Dq}{2}.
\label{eq:app-quadrature-count}
\end{equation}
The two Hermitian quadratures have disjoint Pauli-label sets.

All nearest-neighbor couplings within each chain are
strictly positive real numbers.
Writing
$\hat R_n=(\hat b_n+\hat b_n^\dagger)/2$ and
$\hat Q_n=(\hat b_n-\hat b_n^\dagger)/(2i)$ gives
\begin{equation}
\hat b_n\hat b_m^\dagger+\hat b_n^\dagger \hat b_m
=2(\hat R_n\hat R_m+\hat Q_n\hat Q_m).
\end{equation}
Each quadrature has $Dq/2$ Pauli terms, and the two
products have disjoint labels.
One hopping edge therefore contributes
\begin{equation}
K(\hat b_n\hat b_m^\dagger+\hat b_n^\dagger \hat b_m)
=\frac{D^2q^2}{2}.
\label{eq:app-hopping-count}
\end{equation}
There are
$\sum_{j=1}^{\kappa}(N_j-1)=N_{\mathrm{pm}}-\kappa$
edges across the independent chains.

For the system--mode couplings, we consider complex coefficients
with both $\operatorname{Re}c_n\neq0$ and
$\operatorname{Im}c_n\neq0$.
Writing $c_n=u_n+iv_n$ gives
\begin{equation}
c_n\hat b_n+c_n^*\hat b_n^\dagger
=u_n(\hat b_n+\hat b_n^\dagger)
+v_n\,i(\hat b_n-\hat b_n^\dagger).
\end{equation}
Both quadratures contribute, so
\begin{equation}
K(c_n\hat b_n+c_n^*\hat b_n^\dagger)=Dq.
\label{eq:app-mode-coupling-count}
\end{equation}
Let $\hat A_{S,j}$ be the system coupling operator for channel $j$.
All $N_j$ modes in this chain couple to the same system
operator, and each contributes $Dq\,K(\hat A_{S,j})$ Pauli terms.
Since couplings to different modes have disjoint environmental
Pauli labels, the total system--mode coupling count is
\begin{equation}
K(\hat H_I)=Dq\sum_{j=1}^{\kappa}N_jK(\hat A_{S,j}).
\label{eq:app-system-mode-count}
\end{equation}

Let $K_S$ denote the number of nonidentity Pauli terms
in $\hat H_S$.
For the nonzero mode frequencies used in the resource scans,
and with a nonzero combined identity coefficient,
the enlarged Hamiltonian has
\begin{equation}
\begin{aligned}
K_H\equiv K(\hat H_{SR})
={}&1+K_S+N_{\mathrm{pm}}q\\
&+\frac{N_{\mathrm{pm}}-\kappa}{2}D^2q^2
+Dq\sum_{j=1}^{\kappa}N_jK(\hat A_{S,j}).
\end{aligned}
\label{eq:app-physical-count}
\end{equation}
The terms count the combined identity contribution,
the nonidentity system Hamiltonian, the mode number operators,
the intrachain hopping terms, and the system--mode couplings,
respectively.
These groups have disjoint Pauli labels.
If a mode frequency or the combined identity coefficient
vanishes, the corresponding terms are omitted.

The ancilla projector has the expansion
\begin{equation}
|0\rangle_A\langle0|
=\bigotimes_{r=1}^{p}\frac{\hat I+\hat Z_r}{2},
\end{equation}
which contains $a$ distinct $\hat I/\hat Z$-type labels.
The Hamiltonian block in
Eq.~\eqref{eq:app-resource-dilation}
therefore contributes $aK_H$ terms.
For $\ell\geq1$, the operator
$|\ell\rangle_A\langle0|$ contains $a$ Pauli labels,
half with real coefficients and half with purely imaginary
coefficients.
Combining it with
$\hat V_\ell=\sqrt{\Gamma_\ell}\,\hat b_\ell$ and its Hermitian
conjugate gives $aDq/2$ terms per jump block.
Different jump blocks have different ancilla $\hat X/\hat Y$ positions,
so their labels do not overlap.
The Hamiltonian block contains only ancilla $\hat I/\hat Z$ labels,
whereas each jump block contains at least one ancilla $\hat X/\hat Y$.
Thus,
\begin{equation}
K(\widetilde{\hat H})=aK_H+\frac{N_{\mathrm{pm}}aDq}{2}.
\label{eq:app-dilation-block-count}
\end{equation}

Substituting Eq.~\eqref{eq:app-physical-count} gives
\begin{equation}
\begin{aligned}
K(\widetilde{\hat H})=a\Bigg[
&1+K_S+N_{\mathrm{pm}}q
+\frac{N_{\mathrm{pm}}-\kappa}{2}D^2q^2\\
&+Dq\sum_{j=1}^{\kappa}N_jK(\hat A_{S,j})
+\frac{N_{\mathrm{pm}}Dq}{2}
\Bigg].
\end{aligned}
\label{eq:app-explicit-pauli-count}
\end{equation}

For the spin-boson model, $K_S=1$, $\kappa=1$, and
$K(\hat A_{S,1})=1$, so
\begin{equation}
\sum_{j=1}^{\kappa}N_jK(\hat A_{S,j})=N_{\mathrm{pm}}.
\end{equation}
For the LVC resource scans, the molecular cutoffs are
fixed at $D_c=D_t=8$.
The two system coupling operators are $\hat q_c$ and $\hat q_t$,
each containing $8\log_2(8)/2=12$ Pauli terms.
Consequently,
\begin{equation}
\sum_{j=1}^{\kappa}N_jK(\hat A_{S,j})=12N_{\mathrm{pm}}.
\end{equation}
The LVC system Hamiltonian has $K_S=43$ nonidentity terms:
the electronic energy difference and the two vibrational
number operators contribute seven terms, the two components
of the diagonal tuning-mode coupling contribute 24, and
the off-diagonal coupling-mode term contributes 12.
Thus $K_S=7+24+12=43$.

For the scan at fixed $D=4$, we have $q=2$.
The sampled mode numbers $N_{\mathrm{pm}}=1,3,7,15$
satisfy $a=N_{\mathrm{pm}}+1$.
For the spin-boson model and the two-nonempty-chain
LVC model, respectively,
\begin{align}
K_{\mathrm{SB}}(N_{\mathrm{pm}},4)
&=(N_{\mathrm{pm}}+1)(46N_{\mathrm{pm}}-30),
\label{eq:app-sb-N-count}\\
K_{\mathrm{LVC}}(N_{\mathrm{pm}},4)
&=(N_{\mathrm{pm}}+1)(134N_{\mathrm{pm}}-20),
\quad N_{\mathrm{pm}}\geq2.
\label{eq:app-lvc-N-count}
\end{align}
At $N_{\mathrm{pm}}=1$, the LVC scan has only one
nonempty chain, so $\kappa=1$ and
$K_{\mathrm{LVC}}(1,4)=292$.
Along the sampled sequence, the quadratic leading
coefficients are 46 and 134.

For the scan at fixed $N_{\mathrm{pm}}=4$, we have
$p=3$ and $a=8$.
With $q=\log_2D$,
\begin{align}
K_{\mathrm{SB}}(4,D)
&=8\left[2+4q+\frac32D^2q^2+6Dq\right],
\label{eq:app-sb-D-count}\\
K_{\mathrm{LVC}}(4,D)
&=8\left[44+4q+D^2q^2+50Dq\right].
\label{eq:app-lvc-D-count}
\end{align}
The leading $D^2(\log_2D)^2$ coefficients are therefore
12 and eight, respectively.
At fixed local cutoff, system operator structure, and
number of environmental chains,
$a=O(N_{\mathrm{pm}})$ and the expression inside the
brackets in Eq.~\eqref{eq:app-explicit-pauli-count}
is $O(N_{\mathrm{pm}})$.
Hence $K(\widetilde{\hat H})=O(N_{\mathrm{pm}}^2)$.

\bibliography{references}
\end{document}